# Whose Values Should AI Embed? A Democratic Model for AI Political Decision-Making

Paul Saproza

https://orcid.org/0009-0000-7821-8550

**Abstract**

AI is increasingly deployed in political decision-making, yet the values it embeds tend to reflect a narrow subset of the population. This article asks whether a polity committed to democratic representation should require that the values embedded in AI political decision-making be weighted to reflect the diversity of its demos’ values. I build the case for such a requirement on both rights-based and outcome-based grounds. I then test this democratic model against its two strongest rivals: the freedom model and the epistocratic model. I argue that neither offers a more compelling alternative. I conclude that a minimal normative commitment to democratic decision-making entails that AI political decision-making ought to reflect the diversity of the demos’ values.

# Introduction

As Canada set out to integrate AI into public life, the government (2026a) promised that AI would reflect the values of the Canadian people, more recently elevating this commitment to the second pillar of its National Artificial Intelligence Strategy of “representing and including Canadian voices, languages, and culture” (2026b). When one examines how AI is constructed, this promise proves difficult to keep, given the enduring cultural pluralism within the country. Take the French community. Research evaluating the values reflected by AI shows that AI consistently embeds Anglophone values, marginalizing Francophone communities even when the models are explicitly prompted in French (Tao et al. 2024; Bulté and Terryn 2026; Kearney et al. 2026). Changing the prompt language produces different words, but it rarely captures meaningful cultural diversity, leaving non-Anglophone communities relatively excluded from the values embedded in the system (Bulté and Terryn 2026, 42). The problem is even more acute for communities that are less adequately represented in the training data. In Canada, for instance, this is particularly problematic for the over 600 recognized First Nations communities. These communities, with their distinctive cultures, languages, and arts, represented 4.3% of the total Canadian population in 2011 (Government of Canada 2013).

When a group’s interests are insufficiently represented, one solution is to ensure those interests receive greater weight in relevant decision-making processes. For instance, the Supreme Court of Canada affirmed a duty to consult and accommodate in *Haida Nation v. British Columbia* (2004) and *Taku River Tlingit First Nation v. British Columbia* (2004). Where the Crown contemplates action that may adversely affect established or asserted Aboriginal or treaty rights protected under s. 35 of the Constitution Act (1982), affected Aboriginal communities must be granted not merely formal notice but a substantive voice, one commensurate with the seriousness of the potential infringement on those rights.

Given the broad scientific consensus that AI is biased toward a specific subset of the population, the question arises whether there should be an analogous institutional arrangement to protect the interests of the non-Anglophone communities in Canada in AI-based political decision-making.

As I detail below, there are compelling reasons why Canada may resist doing so, whether because doing so may infringe on freedom, undermine the quality of the outcomes, or prove unfeasible in practice. It may even be tempting to think that the stakes are in any case too low to warrant serious consideration of this question. This would be a mistake. AI already supports reasoning and decision-making in vital public areas, from determining intensive care admissions and predicting defendant recidivism to guiding government investments (Phillips-Wren 2012; Liebowitz 2019; O’Neill, Kliniewicz, and Kemmer 2023). Algorithms powered by AI have become crucial democratic intermediaries, functioning as gatekeepers that shape political debate and facilitate large-scale movement coordination (Duberry 2022, 56–58, 81, 86; Berg and Hofmann 2021, 11–12; Rymon 2026). Finally, AI is rising rapidly (Bubeck et al. 2023; Metz 2023; Kumar, Verma, and Mirza 2024, 9–18, 35–58, 73–90), including in the political domain (McEvoy 2019; de Sousa et al. 2019; Onder and Uzun 2021; van Noordt and Misuraca 2022; Charles, Rana, and Carter 2022; Jungherr and Schroeder 2023; Hjaltalin and Sigurdarson 2024; Korinek 2024, 5–6). Its use in political decision-making, whether it is binding or merely advisory (Han 2025), is a practically entrenched trend that normative theory cannot ignore (Erman and Furendal 2024, 434–35; Han 2025; Tretter 2025; Rymon 2026). This is why the present article does not debate whether AI should be used in political decision-making, but rather how it should be used. There is an urgent need to address the question of whose values AI should encode.

Although I use the case of Canada to make the problem more concrete, the question I aim to address is more general: if a polity endorses the principle of representing all of its demos’ values and interests, as democracies typically do, should the values embedded in AI political decision-making be weighted to reflect the diversity of the demos’ values?

I begin by building the case for this democratic model, distinguishing between two broad kinds of considerations: rights-based and outcome-based. Acknowledging that it is not enough for a proposal to have good pro tanto reasons, and that it must also perform better than the alternatives, I examine what I identify as the two strongest challengers. The freedom model challenges the rights-based considerations, while the epistocratic model challenges the outcome-based ones. Working from a minimal normative commitment to democratic decision-making, I argue that such a commitment requires the values embedded in AI political decision-making to be weighted so as to reflect, as closely as feasible, the full diversity of values held by the legally defined demos. Finally, I address concerns about the feasibility of this democratic model.

## Values and AI Decision-Making

Before I examine the normative principles at stake, some clarifications will help. While there are many finer-grained definitions, I adopt a broad characterization capable of accommodating various accounts. Starting with “values”, they can generally be defined as what people find important in life, closely tied to beliefs, norms, morals, and principles, and often carrying strong affective weight (Bulté and Terryn 2026, 4). At the group level, cultural values are abstract constructs derived from the shared views of a group of people about what is right or wrong (Bulté and Terryn 2026, 4). In the context of technology used for political aims, they can be understood as the normative commitments built into artifacts that are meant to guide political choices, since an artifact favors some views over others and thereby shapes the societies that adopt it (Winner 1980; Sparrow 2023). The relevant artifact under examination here is AI. AI designates machine-based systems that produce outputs (predictions, recommendations, content, or decisions) capable of altering the physical or digital world (Filippucci et al. 2024, 8).

The fact that AI unavoidably embeds certain values (van de Poel 2020a; Gabriel 2020; Benkler et al. 2023; Fish et al. 2025) naturally raises the problem of determining which values it ought to embed. The human-AI alignment problem is the challenge of ensuring that the purpose given to a machine corresponds to the purpose that humans actually want, such that the machine pursues that purpose in the manner people actually intend (Norhashim and Hahn 2024, 1064). At the societal level, this problem has been extensively addressed by a body of research known as social choice ethics in AI. Social choice ethics comprises several aspects, including: standing, that is, who counts as a member of society; measurement, that is, how each person’s ethical values are elicited; and aggregation, that is, how those individual values are combined into a single set of values used for decisions (Baum 2020; 2025, 1616–17). Applied to AI more specifically, it is the approach that aligns an AI system’s values with the values of a given population (Baum 2025, 1617).

Until now, social choice ethics in AI has largely focused on large language models. Large language models are a subclass of AI. They are trained on a large quantity of texts specifically to generate and manipulate natural language, rather than the wider range of tasks (perception, control, prediction) that the broader category of AI encompasses. The focus on large language models is unsurprising, since these AI systems interact directly and extensively with the human values expressed in natural language that are of concern for social choice ethics. Large language models are now solicited on an everyday basis around the world to produce, summarize, or adjudicate between value-laden statements, which makes the question of whose values they encode especially salient and tractable for empirical study.

Current large language models tend to align most closely with the values of Western, secular, and self-expression-oriented societies, such as Germany, Japan, the Netherlands, and the United States, in contrast with countries such as Egypt, India, Iran, and Turkey (Bulté and Terryn 2026, 43). These models are subject to what researchers have termed the WEIRD bias, short for Western, Educated, Industrialized, Rich, and Democratic (Henrich, Heine, and Norenzayan 2010; Atari et al. 2023; Benkler et al. 2023). This stems primarily from the fact that AI training data do not capture global human diversity. Development remains concentrated in a few wealthy countries (Mihalcea et al. 2025, 28662), and intentional alignment processes then shape the final output (Novis-Deutsch, Elyoseph, and Elyoseph 2026, 1572).

In short, it is well established that AI is biased in a way that favors some parts of the population’s values over others (Bolukbasi et al. 2016; Caliskan, Bryson, and Narayanan 2017). However, note that despite the pejorative connotation the term “bias” may carry in ordinary usage, I have hitherto employed it descriptively, without implying any normative judgment. Indeed, bias can be understood in a neutral manner as a systematic and repeatable deviation in a model’s outputs from a reference distribution or ground truth: a model is biased when its predictions are consistently skewed in a particular direction relative to the true value, independently of random error or sampling variance (Amini et al. 2019, 3). So understood, bias is not inherently problematic. It acquires normative significance only when the reference distribution from which the model deviates is one that a given normative framework requires it to approximate (Hadjimatheou and Nathan 2023). This leads to the normative question underlying this article: toward which values should AI be biased?

This question is particularly pressing in the context of political decision-making, that is, when AI is used to process information to produce political judgments or recommendations that affect collective choices (Han 2025). This covers both the cases of binding outcomes, as in AI-Enlightened Preference Voting (Brennan 2016) or AI Delegates with Deliberative Consent (Viehoff 2024), and non-binding outcomes, such as when AI systems deliver guidance in response to citizen queries.

Han (2025) notes that AI political decision-making may also be either democratic or undemocratic. Bridging democratic theory with AI, Nasi (2026, 7–10) explains that a democratic AI is a computational system that actively fosters symmetrical power relations, both in how it is designed and in how it operates within society. I advance a proposal that aims precisely to democratize AI in Nasi’s sense: to ensure that AI political decision-making fosters symmetrical power relations in society, should it be encoded to reflect the demos’ values in all their diversity?

## The Democratic Model: Rights-Based Justification

While democratic theory has already begun to address AI (Wiewiura, Jørgensen, and Ploug 2026; Chehoudi 2026), the literature has not yet made it clear why AI should reflect the diversity of the demos’ values in political decision-making. In this section, I build on the literature in democratic theory and AI value alignment to make the case for this democratic model. I do so on the basis of two kinds of grounds: rights-based grounds, on the one hand, and outcome-based grounds, on the other.

The rights-based justification ultimately hinges on the combination of two claims: that citizens are entitled to symmetrical power relations, and that reflecting the diversity of the demos’ values in AI decision-making is necessary to enact such symmetrical power relations.

There is already a long tradition of defending the idea of more evenly distributing power in society from a rights-based perspective. In particular, the question of who should count in democratic decision-making has been widely studied under the heading of “the demos problem”. The answer remains controversial. The two most prominent candidates are the all-affected principle, which holds that all those whose interests are significantly affected by a decision ought to have a say in making it (Dahl 1970; Goodin, Pettit, and Pogge 2007; Whelan 1983; Gould 2024, 162), as well as the all-subjected principle, which defines the relevant constituency by subjection to the binding authority of the decision-making body (Näsström 2011; Abizadeh 2012; Song 2012; Goodin 2016). Each principle generates different practical implications for who counts as a member of the demos. This article does not purport to resolve this long-standing debate, nor does it need to. What matters is that, whatever the correct principle for determining whose values should count and to what extent, there exists an empirical reality in which current political regimes have already had to settle whose values should count and to what extent. This is codified by law on the basis of several key criteria, typically including citizenship, age, and often place of residence for local elections. In Canada, for instance, federal enfranchisement is defined by the Canada Elections Act as extending to every citizen aged eighteen or older, regardless of language or ethnic origin. In this way, the law fixes who counts as a member of the demos for the purposes of federal decision-making. I do not mean to suggest that this is the most desirable way of determining the demos, but for reasons of feasibility, I propose to use this legal basis as a reasonable criterion for determining the relevant demos for democratic decision-making.

Beyond enfranchisement, the law also defines other dimensions of power relations within this demos. Although there are exceptions, the distribution of formal voting power is usually based on the “one person, one vote” principle (Felsenthal and Machover 1998; Wodak 2025, 34). This means that whoever is enfranchised has as much say over the outcome as any other enfranchised person. Canada shows this expectation at work. A constitutional convention requires that Supreme Court appointments maintain regional balance and, since 1949, bijural balance between common law and civil law. The result is a judiciary that mirrors the demos’ internal diversity. Here again, I propose to rely on the principle legally defined for any given democratic decision-making process.

Having established the basis of the demos, I now turn to how its diversity ought to be represented across the branches of government. Following democratic principles, it is expected that political decisions are ultimately made by the demos in all its diversity. This is why the parliament is normally elected by the demos itself, and the executive branch typically receives its mandate from the parliament (elected by the demos) or from the demos itself. Even the judiciary itself is expected to represent the people to some extent. In Canada, this expectation is reflected, for instance, in the constitutional convention requiring that Supreme Court appointments maintain regional and, since 1949, bijural (common law and civil law) balance, thereby ensuring that the judiciary itself mirrors the demos’ internal diversity.

It seems reasonable, on this basis, that if AI is to make a political decision, whether it falls within the domain of the executive, the legislative, or the judiciary, the same expectation of representing the people as a whole should apply. In the case of AI, the goal is to minimize the distance between the value bias of the system and the demos’ values. We may term this normative ideal the *democratic model*.

This is, in fact, the promise made by Canadian authorities (Government of Canada 2026a). They organized consultations to gather input from a variety of stakeholders across Canada with the stated objective of ensuring that AI regulations align with Canadian values. In their latest report (Government of Canada 2026b), entitled tellingly “AI for all”, the Minister of Innovation, Science and Industry explains that Canada’s National Artificial Intelligence Strategy aims at “Canadians of every background, regardless of region, ethnicity, or first language having a meaningful voice in the public debates that will define AI’s role in Canadian society”. The government insists that AI should serve all Canadians. However, the way they have interpreted this commitment thus far has been limited to consulting various segments of the population about their vision of AI’s development. While this is an important first step (Wong 2020), this requirement should also be inscribed in the very architecture of the AI system itself when it is used to make decisions for the Canadian people. It is not enough that all the people be consulted about AI governance choices; such inclusivity must also be enacted within the AI system itself. If the current legal definition of the demos is indeed an imperfect but useful first basis, the practical implication for AI value-weighting is that, within the legally defined demos, no individual’s values should be discounted relative to another’s. An AI system making a political decision about, say, which language a child is taught to read in should give equal individual formal weight to the values of an Anglophone in Vancouver, an Inuk resident of Nunavut, and a Francophone resident of Quebec.

However, current AI systems do not honor this equal formal standing. Large language models carry a documented WEIRD bias (Johnson 2022; Atari et al. 2023; Benkler et al. 2023; Novis-Deutsch, Elyoseph, and Elyoseph 2026, 1564). As a result, the normative priorities of Francophone Canadians are systematically underweighted in any AI-generated political recommendation. The same holds a fortiori for the hundreds of distinct Aboriginal nations, whose languages and knowledge systems are almost entirely absent from major training sources. As I illustrated in the introduction, even when models are prompted in French or in an Aboriginal language, the underlying value structure remains biased toward Anglophone literature (Tao et al. 2024; Bulté and Terryn 2026; Kearney et al. 2026), so that the model’s outputs misrepresent the normative priorities of these communities not merely at the level of vocabulary but at the deeper level of value structure. In Canada, even where French- and English-language media cover similar broad AI topics (Dandurand, McKelvey, and Roberge 2023), recent research evaluates LLM alignment on World Values Survey dimensions across French-speaking Canada and Anglophone contexts (Lee 2025) and documents linguistic difficulties and threats to Quebec cultural identity when commercial AI is used in French (Harvey 2026). The equal formal voting power guaranteed by law is in practice not matched by any equivalent value-representational equality in the AI systems increasingly deployed to support the political decisions that affect these communities.

In sum, the rights-based justification holds that citizens are entitled to symmetrical power relations, and that encoding the diversity of the demos’ values in AI decision-making is necessary to enact those symmetrical power relations. Therefore, at least in the context of political decision-making, AI systems should be weighted to reflect the diversity of the demos’ values. The underweighting of Francophone and Aboriginal values by current AI systems is thus a failure of equal standing and of symmetrical power relations, whether or not it lowers decision quality; the rights-based case therefore stands independently of the outcome-based case below.

# The Democratic Model: Outcome-Based Justification

After having examined the rights-based grounds for reflecting the full diversity of the demos’ values in AI political decision-making, I turn to the outcome-based grounds.

I identify two main grounds for outcome-based justification. The first is that reflecting the diversity of the demos’ values in AI political decision-making may lead to higher-quality decisions. This claim draws primarily on the principle behind collective intelligence ecosystems (Rask et al. 2024, 13). By incorporating a wide range of perspectives, experiences, and expertise, democracies benefit from a richer pool of ideas and insights (Baum 2025, 1617). Because divergent human values contribute to good choices, the standards used to evaluate knowledge must encompass a plurality of perspectives (Novis-Deutsch, Elyoseph, and Elyoseph 2026, 1562–63). Consider the Canadian language-policy context once more. An AI that draws on Anglophone, Francophone, and diverse Aboriginal value frameworks might generate a richer and more accurately scoped set of options, that no unilingual process could produce.

Hélène Landemore (2011) defends the “diversity-trumps-ability” theorem. This theorem suggests that a randomly selected group of individuals with varied abilities can outperform highly skilled experts, thereby supporting the case for democracy (Hong and Page 2004; Page 2007). The validity of the theorem has been disputed by scholars such as Paul Quirk (2014), Abigail Thompson (2014), Sameer Bajaj (2014), and Jason Brennan (2014). I return to the epistocratic criticism later. However, if the theorem’s benefits are confirmed and the discounted values carry information relevant to the decision, the exclusion of certain groups by AI would reduce epistemic quality.

The second ground for outcome-based justification concerns not the quality of the final decisions but the desirable effects on the attitudes of the participants themselves. A key advantage is that reflecting the diversity of the demos’ values may more effectively foster empirical legitimacy. Research on the distance between computational actions and societal values (Koster et al. 2022; Ovadya 2023; Konya et al. 2023; Ji et al. 2024; Ovadya et al. 2025) is largely motivated by the idea that reflecting everyone’s values yields more democratically legitimate outcomes. It produces public policies that command broader support (Rask et al. 2024, 13). In the Canadian context, an AI system that manifestly incorporates Francophone and Aboriginal values into its recommendations better ensures that these communities will regard the resulting policy as their own rather than as one that was imposed upon them.

In sum, I have advanced the normative case for the democratic model on two grounds, the rights-based ground carrying the main justificatory weight and the outcome-based ground being supplementary. Under the rights-based ground, I presented the argument that citizens are entitled to symmetrical power relations, and that AI reflecting the diversity of the demos’ values is a necessary condition for realizing that entitlement. Under the outcome-based ground, I presented first the argument that AI reflecting the diversity of the demos’ values may produce, under the conditions stated above, higher-quality decisions, and second the argument that it has desirable effects on the attitudes of the people. These arguments are certainly not exhaustive. They are pro tanto reasons that collectively make a strong case for requiring that AI reflect the diversity of the demos’ values, but they are not an all-things-considered account. Although it would not be feasible to review all potential alternatives, the next section works toward this all-things-considered account by examining what I identify as the two strongest candidates competing with the democratic model.

# The Freedom Model

Just as the democratic model can be grounded on both rights-based and outcome-based justifications, its competitors challenge the democratic model along the same two dimensions. In what follows, I examine two such challenges: a rights-based challenge, the freedom model, addressed in this section, and an outcome-based challenge, the epistocratic model, addressed in the next.

The freedom model in its stronger version leaves value-weighting in AI systems used in public decision-making to the free market. In this case, no specific constraint bears on developers of AI systems regarding what values their AI systems must embed when deployed in the public domain. This arrangement finds its normative justification in a foundational commitment in liberal democratic theory: that individual freedom, or autonomy depending on the exact account, is the primary normative consideration. Applied to AI, this commitment holds that value-weighting in AI systems should not be externally mandated, whether by the state, a regulatory authority, or the demos as a collective. On this view, imposing a particular value-weighting scheme on AI developers constitutes an undesirable restriction on freedom.

The problem, however, with applying this account to AI political decision-making is deciding whose freedom should be considered. While one person may think that only their own values should be reflected in AI decision-making, another might want it to reflect other values too. This becomes even more complicated once a notion of collective freedom is introduced. Where individual freedom ends and collective obligation begins is one of the oldest and most persistently contested questions in liberal political theory. Mill’s (1859, chap. 1 paragraph 9) harm principle permits restrictions on liberty only to prevent harm to others. In contemporary debates, libertarians such as Nozick (1974), who ground political authority in self-ownership and the inviolability of individual rights, diverge sharply from republicans such as Pettit (2012, 84), who argue that genuine freedom requires non-domination rather than mere non-interference. The debate is all the more complicated as it also depends largely on what is meant by “liberty”. For instance, Berlin’s (1969, 122) famously distinguishes between negative liberty, i.e. freedom from interference, and positive liberty, i.e. freedom to participate meaningfully in collective self-governance. Despite the deep historical roots of this debate, no consensus has yet emerged.

It seems that all the major traditions have nonetheless converged on the minimal claim that the scope of individual freedom is not unlimited but is defined, at least in part, by its relation to the equivalent freedom of others. This is clearly rendered in contemporary democratic regimes. As the Canadian Supreme Court (2007) recognized, “Most modern constitutions recognize that rights are not absolute and can be limited if this is necessary to achieve an important objective and if the limit is appropriately tailored, or proportionate”. Applied to the regulation of AI political decision-making in the public domain, this constraint implies that value-weighting should not be left to the unconstrained discretion of developers (or company executives, or any other group commanding them), as it would infringe on others’ freedom.

It is thus possible to turn to a more moderate version, which broadly corresponds to the status quo. Currently, organizations and governmental institutions across different geographical regions have formulated governance frameworks to guide the responsible development of artificial intelligence. In the United States, there is the AI Bill of Rights, the NIST AI Risk Management Framework, and federal AI policy (2022; Tabassi 2023; 2023). There are also initiatives from the EU High-Level Expert Group on AI and the IEEE (van de Poel 2020b), and more recently from the European Parliament and the Council ([2024] 2024). China has its AI Governance Principles and Ethical Norms, along with a regulatory framework for generative AI (National New Generation Artificial Intelligence Governance Expert Committee 2019, 2021; Cyberspace Administration of China et al. 2023). Getting back to the Canadian example, there are also important efforts to regulate automated decision-making, responsible generative AI, privacy protection, and public-sector AI governance (Treasury Board of Canada Secretariat 2019, 2025; Innovation, Science and Economic Development Canada 2023; Office of the Privacy Commissioner of Canada et al. 2023). These initiatives clarify some legal boundaries, emphasizing principles such as fairness, transparency, accountability, privacy, safety, and human oversight. However, as long as the AI systems developed for public use remain within these boundaries, developers remain free to reflect (or not to reflect) the demos’ values as they see fit. What matters here is that, even in its moderate version, the freedom model does not constrain the developers to any particular value-weighting scheme.

I argue that even this more moderate version is undesirable in democracy, for the reason that restrictions on others’ freedom is likely to worsen over time. The group whose values are given greater consideration by the AI systems in public political decision-making may accumulate even more power as AI systems make decisions that favor them, further entrenching existing power asymmetries. This may be done intentionally. Those who hold power over AI technology in political decision-making could modify the algorithms so that AI political decision-making serves their own interests (Huang, Papyshev, and Wong 2025, 13). This problem is already at play in the use of AI-based algorithms that determine what people see on the internet, which can be manipulated to serve one’s interests at the expense of others’ interests (Vlados et al. 2018; Walther 2021; Krishna 2024). The problem is exacerbated by the fact that funding for AI tools mostly originates from groups that already occupy a privileged position (Mihalcea et al. 2025, 28661), who could leverage this advantage to further entrench their privileged position. In the most extreme case, AI political decision-making may be turned into an oligarchic or autocratic tool suppressing dissenting voices, directing electoral outcomes, and controlling populations (Diamond 2019; Risse 2022; Hernández 2025, 1952).

But it may equally be done unintentionally. Although one may not realize that the AI gradually comes to favor only a privileged group at the expense of others, the result would be the same. The freedom model is therefore not an attractive solution. What it actually does is remove any constraint, in a way that favors asymmetrical power relations, while democracy aims for symmetrical ones instead (Nasi 2026).

If the freedom model, which competes with the rights-based justification of the democratic model, does not constitute a sufficiently convincing alternative, perhaps a model that challenges the outcome-based justifications of the democratic model would fare better. In the next section, I examine what I identify as the most serious challenger to the democratic model for AI political decision-making: the epistocratic model.

## The Epistocratic Model

The principal alternative challenging the outcome-based justification of the democratic model contests that reflecting the full diversity of the demos’ values would produce the best decisions, particularly in terms of epistemic quality. It holds that AI political decision-making improves in quality when the values of those with greater competence are given more weight. We may call this the *epistocratic model*. Since experts may themselves diverge in their value commitments, this model favors a more heavily weighted subset of values rather than a single set.

The epistocratic model is explicitly non-democratic in its ambitions: it holds that political decisions are better when the values of experts carry more weight than those of the ordinary citizens composing the demos. This is a proposal that makes sense in light of studies demonstrating that average voters possess very low levels of basic political knowledge and social scientific understanding (Delli Carpini and Keeter 1996; Caplan 2007; Somin 2013). Epistocracy has recently undergone a revival in political theory, defended by scholars such as Brennan (2011, 713) and Mulligan (2018). Current democracies already partially concede ground to these views. They incorporate competence-based filters in several respects. Age thresholds for voting are widely justified on grounds of political maturity, which can be understood as a form of competence. Judicial review empowers unelected constitutional experts to invalidate majoritarian decisions. Parliamentary representation is justified partly by the expectation that elected representatives will acquire and deploy greater substantive expertise than the average citizen before making decisions. As for the executive branch, its members are typically selected on the basis of technical qualification, so that day-to-day executive decision-making already channels a significant share of expert judgment. Seen in this light, the proposal that AI decision-making should give more weight to experts’ values is an attractive proposition.

However, the literature advances at least three reasons why one should not indulge this temptation. The first is that although technocratic governance may try to frame political questions as purely technical problems, political decisions are not solely a matter of competence (Fischer 1990). For questions that lack a single correct standard, favoring the values of the more expert segment of the population over the rest cannot be justified. For instance, if Canada needs to decide which language children should be taught to read in (Cree, French, or English), this is not a question with a purely technically correct answer that expert knowledge can determine from a neutral standpoint, but a question that involves values, namely, which identities and cultures should be reproduced across generations. The epistocratic model has no purchase on genuinely value-contested questions of this kind.

Moreover, while it is correct that technical expertise may inform empirical predictions or policy means, choices among competing political options often involve however a choice among different values that belong to the political community rather than to technical specialists (Fischer 1990, 2003; Jasanoff 1994). This means that the selection of relevant facts embeds normative commitments that expertise alone cannot justify. This applies similarly for judgments about acceptable risks and tolerable trade-offs.

The second reason counting against the epistocratic model is that weighting values in AI decision-making to reflect the demos’ diversity may not in fact produce inferior decisions. I have already presented the argument that cognitive diversity may enhance the overall epistemic quality of decision-making (Hong and Page 2004; Page 2007; Landemore 2011), under the conditions stated in the outcome-based section (that the discounted values carry information relevant to the decision). While this is still subject to debate (Brennan 2025), there is another reason to think that reflecting everyone’s values would result in better decisions than a decision-making process that favors experts’ values. Considering everyone’s values forces those with greater competence to take everyone’s needs into account (Mill 1861), thereby preventing the gradual drift whereby the more competent tend to neglect the concerns of the rest. This is the conclusion that has been drawn from Sen’s (1999, 152) study, which found that no substantial famine has ever occurred in any independent country with a democratic government and a relatively free press. The finding suggests that catastrophic policy failure may be prevented by decision-makers having to take into account the full range of citizens’ values. Transposed to AI political decision-making, this suggests that it will be less likely to avoid the neglect of vulnerable or minority populations if they are constrained to reflect the values of the demos’ in its full diversity, rather than presenting a bias toward experts’ values.

Furthermore, the specificity of AI decision-making, as compared with human decision-making, generates a distinctive argument against giving less weight to non-experts’ values in the AI system itself. This argument relies on Bostrom’s orthogonality thesis (Bostrom 2014, 107), which states that more or less any level of intelligence could in principle be combined with more or less any final goal. The scope of this thesis is debated, and it is most defensible when intelligence is understood instrumentally (Müller and Cannon 2022). The thesis is analogous to Hume’s ([1739] 2000, sec. 2.3.3) claim that reason alone cannot motivate action, although it does not presuppose that claim (Bostrom 2012). On this view, instrumental intelligence alone does not necessarily bring moral motivation (Bostrom 2012; Armstrong 2013). Critics have questioned how much follows from this. Petersen (2017) argues that a superintelligence would have to learn complex goals by reasoning about them, which makes ethical superintelligence more probable than Bostrom allows. Chorost (2016) argues that an AI capable of wanting anything would have to develop a moral sense, which reasoning would tend to improve. Loosemore (2012) argues, more narrowly, that an AI which badly misread a benevolent goal could never become superintelligent. The orthogonality thesis does not show that a tendency towards morality is impossible or improbable, but it denies that such a tendency is necessary, following the fact that instrumental rationality remains compatible in principle with more or less any final end, even as reasoning becomes more advanced. If this is correct, the question of whose values the AI embeds can be separated from the question of the AI’s instrumental competence in processing information and aggregating those values, since the objective can be modified without changing AI capacity. This weakens the worry that democratic value-weighting would degrade the competence of AI political decision-making.

Taking stock, three interrelated lines of argument count against the epistocratic model: value-contested political questions admit of no technically correct answer, the quality of the decisions may not be improved as much as with the democratic model, and an AI system’s instrumental competence in processing information and aggregating values is independent of whose values set its ends. Moreover, the epistocratic considerations leave untouched the rights-based case for the democratic model developed in the preceding sections. Taken together, these considerations establish that the epistocratic model is a less compelling alternative to the democratic model.

# The Feasibility of the Democratic Model

Having examined the alternative freedom model and the epistocratic model, it emerges that the democratic model remains the most desirable ideal. A last concern that I should address is that although one may be convinced that the democratic model is normatively compelling, it faces a difficulty common to all ideal-theoretic proposals: such ideals may not be achievable in practice. In this respect, the freedom model, because it does not insist on specific constraints, appears more tractable insofar as it does not face the same feasibility challenges. This may explain its current appeal: as the world is still coming to terms with this technology, which is highly promising but concretely constrained by many practical factors, the willingness to impose additional requirements of the kind the democratic model demands is low. One may even worry that what the democratic model requires is impossible to implement.

Ensuring that AI decision-making remains empowering for the whole demos, and not only for a subset of it, can be secured at two levels. First, at the meta-level, the implication is that the demos must remain in charge of deciding whose values the AI is representing. This is the position Wong (2020) develops compellingly. Using the all-affected principle, he explains that people whose lives are shaped by algorithmic decisions have a real right to help choose which values go into those algorithms. Through his Accountability for Reasonableness Framework, he argues that fairness decisions must happen in the open and come with reasons that even the most vulnerable people can accept. Those choices also need to be open to change through formal dispute mechanisms. Ultimately, the demos must be in charge because deciding whose values win out is a question of political legitimacy that no technical process can settle for society. Even if the public does not have technical expertise, the final say should belong to the people.

Wong’s requirement that AI algorithms be governed by the people is an important condition. However, I go further by arguing that this is not sufficient to ensure democratic AI decision-making. The point is that the demos should not only be in charge at the meta-level but must also constrain AI at the operational level, that is, at the level of how the tool itself functions and what values it encodes. Even if AI governance aligns with democratic recommendations at the meta-level, it can still lead to an AI that carries only the values of the Anglophone majority at what may be called by contrast the operational level. This happens because there is no constraint on the value-weighting built into the model itself. Therefore, if the decision-making is going to be democratic, the AI system itself should not only be authorized democratically, it should also embed the full diversity of values across the demos. The requirement that the AI itself embed the full diversity of the demos’ values constitutes an independent and non-negotiable condition for the decision-making to be democratic.

Then, the feasibility concern becomes not a legal but a technical one: can AI be encoded to reflect the full diversity of the demos’ values? While I do not claim to provide a definitive answer to this question, two considerations support the view that this concern should not undermine the normative advances made in this article.

First, the proposition that we should not concern ourselves with ideal models that are too removed from current implementation capacity has been extensively criticized in the literature (Valentini 2017; Erman and Möller 2022; Volacu 2025). Normative theory that is not completely fact-sensitive retains value as a direction to approximate even when not yet fully realizable.

Second, there are good reasons to think that the capacity to reflect the diversity of the demos’ values in AI decision-making is not far from reach. Indeed, what would this require? The first step is learning what people value. For that task, surveys are imperfect proxies because they cannot show all the details inside individual value systems, yet they still offer a useful first picture of the variety of values in a given demos. Standardized instruments such as the World Values Survey (Haerpfer et al. 2022) have demonstrated their capacity to capture systematic cross-cultural variation in value priorities at the population level (Benkler et al. 2023, 2). Some progress has already been made in Canada toward this end, where a national consultation yielded more than 11,000 submissions from workers, entrepreneurs, researchers, students, and community leaders, as well as insights from a 28-member expert AI Strategy Task Force, with contributions from First Nations, Métis, and Inuit leaders, arts and culture organizations, labor and environmental groups, and many others concerned about economic growth, AI safety, and child welfare (Government of Canada 2026b).

The second element needed is a calibrating mechanism that can adjust the values embedded in AI to tend toward the values of the demos. Researchers have developed several approaches to calibrate the values embedded in AI, whether done with data pre-processing, in-processing, or post-processing (Amini et al. 2019, 2). Existing debiasing methods may be grouped according to three branches: resampling approaches that address class imbalances (More 2016; Zhou and Liu 2006; Lu, Guo, and Feldkamp 1998), generative approaches that produce fairer training datasets through adversarial networks or data transformations (Sattigeri et al. 2018; Calmon et al. 2017), and supervised clustering methods that identify biases in imbalanced datasets (Nguyen, Bouzerdoum, and Phung 2008). Each of these branches has clear limits that researchers know well. For one thing, they cannot fix within-class biases, and they also fail to generalize adaptively during training. Furthermore, they work only with low-dimensional data. To solve these problems, Amini et al. (2019) offer a tunable debiasing algorithm that uses a variational autoencoder to learn the target task and the underlying latent distribution of the training data at the same time, so as to spot underrepresented subgroups and raise their sampling frequency without needing any manual labeling. This ability to fix underrepresentation makes their method directly useful for the democratic model of AI value-weighting that I have defended in this article.

A last and more general point that may be stressed toward defending the feasibility of the democratic model in AI political decision-making is that technical progress in this domain is advancing at a remarkable pace (Tang et al. 2020; Booth et al. 2025). Google Scholar lists more than 21,000 references for “value alignment AI” published in 2026. Feasibility constraints on implementing the democratic model are likely to continue narrowing as the field matures.

# Conclusion

As AI increasingly serves political decision-making, the question of whose values AI systems encode emerges as a fundamental challenge for democratic theory and practice. This article has examined whether the values embedded in AI political decision-making should be weighted to reflect the diversity of the demos’ values. I have built the case for this democratic model on both rights-based and outcome-based reasons. Acknowledging that these remain *pro tanto* considerations which may be challenged by even more compelling models, I have examined two such alternatives. While the freedom and the epistocratic models may initially appear attractive options, I have argued that they are, on balance, less defensible than the democratic model. Finally, I have addressed an objection on feasibility, defending the relevance of the democratic model even if it were not immediately implementable, while suggesting that full implementation may be closer than it initially appears.

While this article argues for the desirability and increasing technical feasibility of the democratic model, several questions remain open for future exploration. On the desirability front, further work may identify models more compelling than the democratic model, and the democratic model may benefit from further normative refinement. On the feasibility front, further research is needed to explore the best ways to approximate the democratic ideal. To this aim, pilot experiments could be conducted at the local level, before broader generalization is attempted. This graduated approach would ensure that the democratic model is refined through iterative feedback between theory and practice.

# References

Abizadeh, Arash. 2012. “On the Demos and Its Kin: Nationalism, Democracy and the Boundary Problem.” *American Political Science Review* 106 (4): 867–82.

Amini, Alexander, Ava P. Soleimany, Wilko Schwarting, Sangeeta N. Bhatia, and Daniela Rus. 2019. “Uncovering and Mitigating Algorithmic Bias Through Learned Latent Structure.” In *Proceedings of the 2019 AAAI/ACM Conference on AI, Ethics, and Society*, 289–95. AIES ’19. New York, NY, USA: Association for Computing Machinery. doi:10.1145/3306618.3314243.

Armstrong, Stuart. 2013. “General Purpose Intelligence: Arguing the Orthogonality Thesis.” *Analysis and Metaphysics* 12: 68–84.

Atari, Mohammad, Mona J Xue, Peter S Park, Damián E Blasi, and Joseph Henrich. 2023. “Which Humans?” September 22. doi:10.31234/osf.io/5b26t.

Bajaj, Sameer. 2014. “Review of Democratic Reason: Politics, Collective Intelligence, and the Rule of the Many, by Hélène Landemore.” *Ethics* 124 (2): 426–31. doi:10.1086/673507.

Baum, Seth D. 2020. “Social Choice Ethics in Artificial Intelligence.” *AI & Society* 35 (1): 165–76.

———. 2025. “Manipulating Aggregate Societal Values to Bias AI Social Choice Ethics.” *AI and Ethics* 5 (2): 1615–27. doi:10.1007/s43681-024-00495-6.

Benkler, Noam, Drisana Mosaphir, Scott Friedman, Andrew Smart, and Sonja Schmer-Galunder. 2023. “Assessing LLMs for Moral Value Pluralism.” December 8. doi:10.48550/arXiv.2312.10075.

Berg, S, and J Hofmann. 2021. “Digital Democracy.” *Internet Policy Review*. doi:10.14763/2021.4.1612.

Berlin, Isaiah. 1969. “Two Concepts of Liberty.” In *Four Essays on Liberty*, edited by Isaiah Berlin. London: Oxford University Press.

Bolukbasi, T., K. W. Chang, J. Y. Zou, V. Saligrama, and A. T. Kalai. 2016. “Man Is to Computer Programmer as Woman Is to Homemaker? Debiasing Word Embeddings.” In *Advances in Neural Information Processing Systems*, edited by D. D. Lee, M. Sugiyama, U. V. Luxburg, I. Guyon, and R. Garnett.

Booth, Robert, Harry Fischer, Alessia Amitrano, and Tara Herman. 2025. “‘It’s Going Much Too Fast’: The Inside Story of the Race to Create the Ultimate AI.” *The Guardian: Technology*, December 1. https://www.theguardian.com/technology/ng-interactive/2025/dec/01/its-going-much-too-fast-the-inside-story-of-the-race-to-create-the-ultimate-ai.

Bostrom, Nick. 2012. “The Superintelligent Will: Motivation and Instrumental Rationality in Advanced Artificial Agents.” *Minds and Machines* 22 (2): 71–85.

———. 2014. *Superintelligence: Paths, Dangers, Strategies*. Oxford: Oxford University Press.

Brennan, Jason. 2011. “The Right to a Competent Electorate.” *The Philosophical Quarterly* 61 (245): 700–724.

———. 2014. “How Smart Is Democracy? You Cant Answer That Question a Priori.” *Critical Review*. doi:10.1080/08913811.2014.907040.

———. 2016. *Against Democracy*. Princeton, NJ: Princeton University Press.

———. 2025. “The Ethics and Rationality of Voting.” In *The Stanford Encyclopedia of Philosophy*, edited by Edward N. Zalta and Uri Nodelman, Spring 2025. Metaphysics Research Lab, Stanford University. https://plato.stanford.edu/archives/spr2025/entries/voting/.

Bubeck, Sébastien, Varun Chandrasekaran, Ronen Eldan, Johannes Gehrke, Eric Horvitz, Ece Kamar, Peter Lee, et al. 2023. “Sparks of Artificial General Intelligence: Early Experiments with GPT-4.” [object Object]. doi:10.48550/ARXIV.2303.12712.

Bulté, Bram, and Ayla Rigouts Terryn. 2026. “LLMs and Cultural Values: The Impact of Prompt Language and Explicit Cultural Framing.” *Computational Linguistics*, May, 1–88. doi:10.1162/COLI.a.583.

Caliskan, A., J. J. Bryson, and A. Narayanan. 2017. “Semantics Derived Automatically from Language Corpora Contain Human-Like Biases.” *Science* 356 (6334). doi:10.1126/science.aal4230.

Calmon, F, D Wei, B Vinzamuri, K. N Ramamurthy, and K. R Varshney. 2017. “Optimized Pre-Processing for Discrimination Prevention.” In *Advances in Neural Information Processing Systems*.

Canada, Government of. 2013. “The Daily — 2011 National Household Survey: Aboriginal Peoples in Canada: First Nations People, Métis and Inuit.” Statistics Canada. May 8. https://www150.statcan.gc.ca/n1/daily-quotidien/130508/dq130508a-eng.htm?HPA.

Caplan, Bryan Douglas. 2007. *The Myth of the Rational Voter*. Princeton: Princeton University Press.

Charles, V, N. P Rana, and L Carter. 2022. “Artificial Intelligence for Data-Driven Decision-Making and Governance in Public Affairs” 39.

Chehoudi, Rafaa. 2026. “Artificial Intelligence and Democracy: Pathway to Progress or Decline?” *Journal of Information Technology & Politics* 23 (3). Routledge: 294–309. doi:10.1080/19331681.2025.2473994.

Chorost, Michael. 2016. “Let Artificial Intelligence Evolve.” https://slate.com/technology/2016/04/the-philosophical-argument-against-artificial-intelligence-killing-us-all.html.

*Constitution Act, 1982*. 1982.

Cyberspace Administration of China, National Development and Reform Commission, Ministry of Education, Ministry of Science and Technology, Ministry of Industry and Information Technology, Ministry of Public Security, and National Radio and Television Administration. 2023. *Interim Measures for the Management of Generative Artificial Intelligence Services*. Government of the People’s Republic of China. https://www.cac.gov.cn/2023-07/13/c_1690898327029107.htm.

Dahl, Robert A. 1970. *After the Revolution*. New Haven, CT: Yale University Press.

Dandurand, Guillaume, Fenwick McKelvey, and Jonathan Roberge. 2023. “Freezing Out: Legacy Media’s Shaping of AI as a Cold Controversy.” *Big Data & Society* 10 (2). SAGE Publications Ltd: 20539517231219242. doi:10.1177/20539517231219242.

Delli Carpini, M. X., and S. Keeter. 1996. *What Americans Know about Politics and Why It Matters*. New Haven: Yale University Press.

Diamond, Larry. 2019. “The Road to Digital Unfreedom: The Threat of Postmodern Totalitarianism.” *Journal of Democracy* 30 (1). Johns Hopkins University Press: 20–24. https://muse.jhu.edu/pub/1/article/713719.

Duberry, Jérôme. 2022. *Artificial Intelligence and Democracy: Risks and Promises of AI-Mediated Citizen–Government Relations*. Cheltenham: Edward Elgar Pub.

Erman, Eva, and Markus Furendal. 2024. “Artificial Intelligence and the Political Legitimacy of Global Governance.” *Political Studies* 72 (2): 421–41. doi:10.1177/00323217221126665.

Erman, Eva, and Niklas Möller. 2022. “Is Ideal Theory Useless for Nonideal Theory?” *The Journal of Politics* 84 (1): 525–40. doi:10.1086/714764.

European Parliament and Council of the European Union. (2024) 2024. *Regulation (EU) 2024/1689 Laying down Harmonised Rules on Artificial Intelligence (Artificial Intelligence Act)*. https://eur-lex.europa.eu/legal-content/EN/TXT/PDF/?uri=OJ:L_202401689.

Felsenthal, Dan, and Moshé Machover. 1998. *The Measurement of Voting Power: Theory and Practice*. Problems and Paradoxes. Cheltenham: Edward Elgar.

Filippucci, F, P Gal, C Jona-Lasinio, A Leandro, and G Nicoletti. 2024. “The Impact of Artificial Intelligence on Productivity, Distribution and Growth.” OECD Artificial Intelligence Papers. OECD.

Fischer, Frank. 1990. *Technocracy and the Politics of Expertise*. Newbury Park, Calif.: SAGE Publications, Inc.

———. 2003. *Reframing Public Policy: Discursive Politics and Deliberative Practices*. Oxford University Press. doi:10.1093/019924264X.001.0001.

Fish, Sara, Paul Gölz, David C. Parkes, Ariel D. Procaccia, Gili Rusak, Itai Shapira, and Manuel Wüthrich. 2025. “Generative Social Choice.” March 5. doi:10.48550/arXiv.2309.01291.

Gabriel, Iason. 2020. “Artificial Intelligence, Values, and Alignment.” *Minds and Machines* 30 (3): 411–37.

Goodin, Robert E. 2016. “Enfranchising All Subjected, Worldwide.” *International Theory*. doi:10.1017/S1752971916000105.

Goodin, Robert E., Philip Pettit, and Thomas Pogge, eds. 2007. *A Companion to Contemporary Political Philosophy*. 2nd ed. Blackwell Companions to Philosophy 5. Malden, MA ; Oxford: Blackwell Pub.

Gould, Carol C. 2024. “The All-Affected Principle and Labor Rights.” In *Empowering Affected Interests: Democratic Inclusion in a Globalized World*, edited by Archon Fung and Sean W. D. Gray, 161–76. Cambridge University Press. doi:10.1017/9781009453981.

Government of Canada. 2026a. “The Artificial Intelligence and Data Act (AIDA) – Companion Document.” Innovation, Science and Economic Development Canada. April 7. https://ised-isde.canada.ca/site/innovation-better-canada/en/artificial-intelligence-and-data-act-aida-companion-document.

———. 2026b. “Canada’s National Artificial Intelligence Strategy: AI for All.” Innovation, Science and Economic Development Canada. June 8. https://ised-isde.canada.ca/site/ised/en/canadas-national-artificial-intelligence-strategy-ai-all.

Hadjimatheou, Katerina, and Christopher Nathan. 2023. “The Ethics of Predictive Policing.” In *Oxford Handbook of Digital Ethics*, edited by Carissa Véliz. Oxford; New York: Oxford University Press.

Haerpfer, C., R. Inglehart, A. Moreno, C. Welzel, K. Kizilova, J. Diez-Medrano, M. Lagos, P. Norris, E. Ponarin, and B. Puranen. 2022. “World Values Survey Wave 7 (2017-2022) Cross-National Dataset.” doi:10.14281/18241.20.

Han, Sung Jun. 2025. “The Question of AI and Democracy: Four Categories of AI Governance.” *Philosophy & Technology* 38 (2): 83. doi:10.1007/s13347-025-00904-6.

Harvey, Maxime. 2026. “Language Matters in the Geography of AI: French-Language Uses of Generative Artificial Intelligence in Filmmaking.” *Iluminace* 37 (3): 57–76. doi:10.58193/ilu.1822.

Henrich, Joseph, Steven J. Heine, and Ara Norenzayan. 2010. “The Weirdest People in the World?” *Behavioral and Brain Sciences* 33 (2–3): 61–83. doi:10.1017/S0140525X0999152X.

Hernández, Nicolás Palomo. 2025. “Towards Automating Deliberation? The Idea of Deliberative Democracy Embedded in Google’s Habermas Machine.” In *Proceedings of the AAAI/ACM Conference on AI, Ethics, and Society*, 8:1951–60. 2. https://ojs.aaai.org/index.php/AIES/article/view/36687.

Hjaltalin, I. T., and H. T. Sigurdarson. 2024. “The Strategic Use of AI in the Public Sector: A Public Values Analysis of National AI Strategies” 41.

Hong, Lu, and Scott E. Page. 2004. “Groups of Diverse Problem Solvers Can Outperform Groups of High-Ability Problem Solvers.” *Proceedings of the National Academy of Sciences of the United States of America* 101 (46): 16385–89.

Huang, Linus Ta-Lun, Gleb Papyshev, and James K. Wong. 2025. “Democratizing Value Alignment: From Authoritarian to Democratic AI Ethics.” *AI and Ethics* 5 (1): 11–18. doi:10.1007/s43681-024-00624-1.

Hume, David. (1739) 2000. *A Treatise on Human Nature*. Edited by David F. Norton and Mary J. Norton. 6th ed. Oxford: Oxford University Press.

Innovation, Science and Economic Development Canada. 2023. “Voluntary Code of Conduct on the Responsible Development and Management of Advanced Generative AI Systems.” Government of Canada. September. https://ised-isde.canada.ca/site/ised/en/voluntary-code-conduct-responsible-development-and-management-advanced-generative-ai-systems.

Jasanoff, Sheila. 1994. *The Fifth Branch: Science Advisers as Policymakers*. Cambridge, Mass: Harvard University Press.

Ji, J., T. Qiu, B. Chen, B. Zhang, H. Lou, K. Wang, Y. Duan, et al. 2024. “AI Alignment: A Comprehensive Survey.” arXiv.

Johnson, S. S. 2022. “Knowing Well, Being Well: Well-Being Born of Understanding: The Urgent Need for Coordinated and Comprehensive Efforts to Combat Misinformation.” *American Journal of Health Promotion : AJHP* 36 (3): 559–81.

Jungherr, A., and R. Schroeder. 2023. “Artificial Intelligence and the Public Arena.” *Communication Theory* 33 (3). doi:10.1093/ct/qtad006.

Kearney, Matt, Miranda Zhang, Shan Carter, Judy Hanwen Shen, Kunal Handa, Jerry Hong, Saffron Huang, et al. 2026. “Claude’s Values Across Models and Languages.” July 13. https://anthropic.com/research/claude-values-models-languages.

Konya, Alper, Leah Schirch, Curtis Irwin, and Aikaterini Ovadya. 2023. “Democratic Policy Development Using Collective Dialogues and AI.” https://arxiv.org/abs/2311.02242.

Korinek, A. 2024. “Economic Policy Challenges for the Age of AI.” Working paper. National Bureau of Economic Research.

Koster, R., J. Balaguer, A. Tacchetti, A. Weinstein, T. Zhu, O. Hauser, et al. 2022. “Human-Centred Mechanism Design with Democratic AI.” *Nature Human Behaviour* 6 (10): 1398–1407.

Krishna, VV. 2024. “AI and Contemporary Challenges: The Good, Bad and the Scary.” *J Open Innov: Technol, Market, Complex* 10 (1).

Kumar, Sachin, Ajit Kumar Verma, and Amna Mirza. 2024. *Digital Transformation, Artificial Intelligence and Society: Opportunities and Challenges*. Frontiers of Artificial Intelligence, Ethics and Multidisciplinary Applications. Singapore: Springer Nature Singapore. doi:10.1007/978-981-97-5656-8.

Landemore, Hélène. 2011. *Democratic Reason: Politics, Collective Intelligence, and the Rule of the Many*. Princeton, NJ: Princeton University Press. doi:10.23943/princeton/9780691155654.001.0001.

Lee, Yeon Mi. 2025. “Navigating Intercultural Competence with ChatGPT: Implications and Recommendations for Foreign Language Education.” *Journal of Language Teaching* 5 (2): 1–8. doi:10.54475/jlt.2025.005.

Liebowitz, Jay. 2019. *The Handbook of Applied Expert Systems*. CRC Press.

Loosemore, Richard. 2012. “The Fallacy of Dumb Superintelligence.” Institute for Ethics and Emerging Technologies Blog. https://web.archive.org/web/20130731094845/http://ieet.org/index.php/IEET/more/loosemore20121128.

Lu, Y., H. Guo, and L. Feldkamp. 1998. “Robust Neural Learning from Unbalanced Data Samples.” In *IEEE Neural Networks Proceedings*. IEEE.

McEvoy, Fiona J. 2019. “Political Machines: Ethical Governance in the Age of AI.” *Moral Philosophy and Politics* 6 (2). De Gruyter: 337–56. doi:10.1515/mopp-2019-0004.

Metz, C. 2023. “The Godfather of A.I. Leaves Google and Warns of Danger Ahead.” *New York Times*.

Mihalcea, Rada, Oana Ignat, Longju Bai, Angana Borah, Luis Chiruzzo, Zhijing Jin, Claude Kwizera, Joan Nwatu, Soujanya Poria, and Thamar Solorio. 2025. “Why AI Is WEIRD and Shouldn’t Be This Way: Towards AI for Everyone, with Everyone, by Everyone.” *Proceedings of the AAAI Conference on Artificial Intelligence* 39 (27): 28657–70. doi:10.1609/aaai.v39i27.35092.

Mill, John Stuart. 1859. *On Liberty*. Edited by John W. Parker. London: Broadview Press.

———. 1861. *Considerations on Representative Government*. London: Parker, Son, and Bourn.

More, A. 2016. “Survey of Resampling Techniques for Improving Classification Performance in Unbalanced Datasets.” *arXiv Preprint*. https://arxiv.org/abs/1608.06048.

Müller, Vincent C., and Michael Cannon. 2022. “Existential Risk from AI and Orthogonality: Can We Have It Both Ways?” *Ratio-New Series* 35 (1): 25–36.

Mulligan, Thomas. 2018. “Do People Deserve Their Economic Rents?” *Erasmus Journal for Philosophy and Economics* 11 (2): 163–90. doi:10.23941/ejpe.v11i2.338.

Nasi, Francesco. 2026. “When Is AI Democratic? Artificial Intelligence and Democratic Empowerment.” *AI & SOCIETY*, May. doi:10.1007/s00146-026-03097-4.

Näsström, Sofia. 2011. “The Challenge of the All-Affected Principle.” *Political Studies* 59 (1): 116–34. doi:10.1111/j.1467-9248.2010.00845.x.

National New Generation Artificial Intelligence Governance Expert Committee. 2019. “Governance Principles for a New Generation of Artificial Intelligence: Developing Responsible

AI.” Ministry of Science and Technology of the People’s Republic of China. June 17. https://www.most.gov.cn/kjbgz/201906/t20190617_147107.html.

———. 2021. “Ethical Norms for New Generation Artificial Intelligence.” Ministry of Science and Technology of the People’s Republic of China. September 25. https://www.most.gov.cn/kjbgz/202109/t20210926_177063.html.

Nguyen, G. H., A. Bouzerdoum, and S. L Phung. 2008. “A Supervised Learning Approach for Imbalanced Data Sets.” In *International Conference on Pattern Recognition*. IEEE.

Noordt, C van, and G Misuraca. 2022. “Artificial Intelligence for the Public Sector: Results of Landscaping the Use of AI in Government Across the European Union.” *Government Information Quarterly* 39.

Norhashim, Hakim, and Jungpil Hahn. 2024. “Measuring Human-AI Value Alignment in Large Language Models.” *Proceedings of the AAAI/ACM Conference on AI, Ethics, and Society* 7 (1): 1063–73. doi:10.1609/aies.v7i1.31703.

Novis-Deutsch, Nurit, Tal Elyoseph, and Zohar Elyoseph. 2026. “How Much of a Pluralist Is ChatGPT? A Comparative Study of Value Pluralism in Generative AI Chatbots.” *AI & SOCIETY* 41 (2): 1561–75. doi:10.1007/s00146-025-02450-3.

Nozick, Robert. 1974. *Anarchy, State and Utopia*. Oxford: Blackwell.

O’Neill, Elizabeth, Michael Kliniewicz, and Michiel Kemmer. 2023. “Ethical Issues with Artificial Ethics Assistants.” In *Oxford Handbook of Digital Ethics*, edited by Carissa Véliz. Oxford; New York: Oxford University Press.

Office of the Privacy Commissioner of Canada, Commission d’accès à l’information du Québec, Information and Privacy Commissioner of Alberta, and Information and Privacy Commissioner for British Columbia. 2023. “Principles for Responsible, Trustworthy and Privacy-Protective Generative AI Technologies.” Office of the Privacy Commissioner of Canada. December 7. https://www.priv.gc.ca/en/privacy-topics/technology/artificial-intelligence/gd_principles_ai/.

Onder, M., and M. M Uzun. 2021. “Roles of Artificial Intelligence (AI) on COVID 19 Pandemic Crisis Management Policies.” *Int. J. Public Administr. Dig. Age* 8.

Ovadya, A. 2023. “‘Generative CI’ Through Collective Response Systems.” arXiv.

Ovadya, A., K. Redman, L. Thorburn, Q. Z. Chen, O. Smith, F. Devine, A. Konya, et al. 2025. “Democratic AI Is Possible. The Democracy Levels Framework Shows How It Might Work.” arXiv.

Page, Scott E. 2007. *The Difference: How the Power of Diversity Creates Better Groups, Firms, Schools, and Societies*. Princeton: Princeton University Press.

Petersen, Steve. 2017. “Superintelligence as Superethical.” In *Robot Ethics 2.0*, edited by Patrick Lin, Keith Abney, and Ryan Jenkins. Oxford University Press.

Pettit, Philip. 2012. *On the People’s Terms: A Republican Theory and Model of Democracy*. Cambridge University Press.

Phillips-Wren, Gloria. 2012. “AI Tools in Decision Making Support Systems: A Review.” *International Journal on Artificial Intelligence Tools* 21 (2). doi:10.1142/S0218213012400052.

Poel, Ibo van de. 2020a. “Embedding Values in Artificial Intelligence (AI) Systems.” *Minds and Machines* 30 (3): 385–409.

———. 2020b. “Embedding Values in Artificial Intelligence (AI) Systems.” *Minds and Machines* 30 (3): 385–409. doi:10.1007/s11023-020-09537-4.

Quirk, Paul J. 2014. “Making It up on Volume: Are Larger Groups Really Smarter?” *Critical Review* 26 (1–2): 129–50. doi:10.1080/08913811.2014.907046.

Rask, Mikko, Bokyong Shin, Mikko Rask, and Bokyong Shin. 2024. “Integrating Paths: Enhancing Deliberative Democracy Through Collective Intelligence Insights.” *Societies* 14 (12). publisher. doi:10.3390/soc14120270.

Risse, M. 2022. “Artificial Intelligence and the Past, Present, and Future of Democracy.” In *The Cambridge Handbook of Responsible Artificial Intelligence: Interdisciplinary Perspectives*, edited by O. Mueller, P. Kellmeyer, S. Voeneky, and W. Burgard. Cambridge University Press.

Rymon, Yuval. 2026. “Of the People, by the Algorithm: How AI Transforms the Role of Democratic Representatives?” *AI & SOCIETY*, January. doi:10.1007/s00146-026-02852-x.

Sattigeri, P, S. C Hoffman, V Chenthamarakshan, and K. R Varshney. 2018. “Fairness GAN.” https://arxiv.org/abs/1805.09910.

Sen, Amartya. 1999. *Development as Freedom*. New York: Knopf.

Somin, I. 2013. *Democracy and Political Ignorance*. Stanford: Stanford University Press.

Song, Sarah. 2012. “The Boundary Problem in Democratic Theory: Why the Demos Should Be Bounded by the State.” *International Theory* 4 (1): 39–68. doi:10.1017/S1752971911000248.

Sousa, W. G. de, E. R. P. de Melo, P. H. D. S. Bermejo, R. A. S. Farias, and A. O. Gomes. 2019. “How and Where Is Artificial Intelligence in the Public Sector Going? A Literature Review and Research Agenda.” *Government Information Quarterly* 36.

Sparrow, Robert. 2023. “How Robots Have Politics.” In *Oxford Handbook of Digital Ethics*, edited by Carissa Véliz. Oxford; New York: Oxford University Press.

Supreme Court of Canada. 2004. *Haida Nation v. British Columbia (Minister of Forests)*.

———. 2007. Canada (attorney general) v.JTI-macdonald corp. Legal case.

Tabassi, Elham. 2023. “Artificial Intelligence Risk Management Framework (AI RMF 1.0).” Gaithersburg, MD: National Institute of Standards and Technology. doi:10.6028/NIST.AI.100-1.

“Taku River Tlingit First Nation v. British Columbia (Project Assessment Director).” 2004.

Tang, Xuli, Xin Li, Ying Ding, Min Song, and Yi Bu. 2020. “The Pace of Artificial Intelligence Innovations: Speed, Talent, and Trial-and-Error.” *Journal of Informetrics* 14 (4): 101094. doi:10.1016/j.joi.2020.101094.

Tao, Yan, Olga Viberg, Ryan S Baker, and René F Kizilcec. 2024. “Cultural Bias and Cultural Alignment of Large Language Models.” *PNAS Nexus* 3 (9): pgae346. doi:10.1093/pnasnexus/pgae346.

Thompson, Abigail. 2014. “Does Diversity Trump Ability?” *Notices of the American Mathematical Society* 61 (9): 1024. doi:10.1090/noti1163.

Treasury Board of Canada Secretariat. 2019. “Directive on Automated Decision-Making.” Government of Canada. https://www.canada.ca/en/government/system/digital-government/digital-government-innovations/responsible-use-ai/automated-decision-making.html.

———. 2025. *AI Strategy for the Federal Public Service 2025–2027*. Ottawa: Government of Canada. https://publications.gc.ca/pub?id=9.949780&sl=0.

Tretter, Max. 2025. “Opportunities and Challenges of AI-Systems in Political Decision-Making Contexts.” *Frontiers in Political Science* 7 (March). Frontiers. doi:10.3389/fpos.2025.1504520.

United States. 2023. *Executive Order 14110: Safe, Secure, and Trustworthy Development and Use of Artificial Intelligence*. Vol. 88. https://www.federalregister.gov/documents/2023/11/01/2023-24283/safe-secure-and-trustworthy-development-and-use-of-artificial-intelligence.

Valentini, Laura. 2017. “On the Messy ‘Utopophobia Vs. Factophobia’ Controversy - A Systematization and Assessment.” In *Political Utopias: Contemporary Debates*, edited by Kevin Vallier and Michael Weber. New York, NY: Oxford University Press.

Viehoff, J. 2024. “Beyond Justice: Artificial Intelligence and the Value of Community.” In *The Oxford Handbook of AI Governance*, edited by J. B. Bullock, M. O. Lazar, and A. Seger, Online edition. Oxford: Oxford Academic. doi:10.1093/oxfordhb/9780197579329.013.71.

Vlados, C., N. Deniozos, D. Chatzinikolaou, and M. Demertzis. 2018. “Towards an Evolutionary Under Standing of the Current Global Socio-Economic Crisis and Restructuring: From a Conjunctural to a Structural and Evolutionary Perspective.” *Res World Econ* 9 (1): 15–33.

Volacu, Alexandru. 2025. “Ideal and Non-Ideal Theory: Some Basic Distinctions.” In *The Routledge Handbook of Non-Ideal Theory*, 27–40. Routledge.

Walther, C. C. 2021. *Technology, Social Change and Human Behavior: Influence for Impact*. Springer Nature.

Whelan, G. Frederick. 1983. “Prologue: Democratic Theory and the Boundary Problem.” In *Liberal Democracy*, edited by J. R. Pennock and J. W. Chapman. New York: New York University Press.

White House Office of Science and Technology Policy. 2022. “Blueprint for an AI Bill of Rights: Making Automated Systems Work for the American People.” Washington, DC: Executive Office of the President of the United States. https://bidenwhitehouse.archives.gov/wp-content/uploads/2022/10/Blueprint-for-an-AI-Bill-of-Rights.pdf.

Wiewiura, Joachim, Amanda Jørgensen, and Thomas Ploug. 2026. “AI and Democracy: Mapping Notions, Debates and Challenges.” *Philosophy & Technology* 39 (3): 158. doi:10.1007/s13347-026-01167-5.

Winner, L. 1980. “Do Artifacts Have Politics?” *Dædalus* 109 (1).

Wodak, Daniel. 2025. “One Person, One Vote.” In *Oxford Studies in Political Philosophy: Volume 11*, edited by Steven Wall, 0. Oxford University Press. doi:10.1093/9780198958666.003.0002.

Wong, Pak-Hang. 2020. “Democratizing Algorithmic Fairness.” *Philosophy & Technology* 33 (2): 225–44. doi:10.1007/s13347-019-00355-w.

Zhou, Z.-H., and X.-Y. Liu. 2006. “Training Cost-Sensitive Neural Networks with Methods Addressing the Class Imbalance Problem.” *IEEE Transactions on Knowledge and Data Engineering* 18 (1).